\documentclass[11pt]{article}

\usepackage[margin=1in]{geometry}
\usepackage{amsmath,amssymb,amsthm,mathtools}
\usepackage{booktabs,enumitem,microtype,needspace}
\usepackage{xcolor}
\usepackage{mathpazo}
\usepackage{authblk}

\newtheorem{thm}{Theorem}[section]
\newtheorem{lem}[thm]{Lemma}

\newtheorem{cor}[thm]{Corollary}
\theoremstyle{definition}
\newtheorem{definition}[thm]{Definition}
\newtheorem{rem}[thm]{Remark}

\numberwithin{equation}{section}

\newcommand{\OPT}{\operatorname{OPT}}
\newcommand{\Val}{\operatorname{Val}}
\newcommand{\ind}{\mathbf{1}}
\newcommand{\E}{\mathbb{E}}
\newcommand{\prb}{\operatorname{Pr}}

\newcommand{\calD}{\mathcal{D}}
\newcommand{\calU}{\mathcal{U}}

\newcounter{algorithm}
\newenvironment{algorithm}[1]{\Needspace{8\baselineskip}\refstepcounter{algorithm}\par\medskip\noindent\textbf{Algorithm \thealgorithm. #1}\par\smallskip}{\par\medskip}
\allowdisplaybreaks[1]

\title{Classical and Quantum Streaming Approximation for Max-$k$SAT}
\author{Jeong Lee}
\author{François Le Gall}
\affil{Graduate School of Mathematics, Nagoya University}
\date{}
\begin{document}
\maketitle

\begin{abstract}
    For every fixed $k\ge 2$, we give two classical streaming algorithms for Max-$k$SAT. On instances with $n$ variables and polynomially many nonempty clauses, each returns a $0.7428$-approximation to the optimal value with probability at least $1-\delta$ for any fixed $\delta\in(0,1)$, using $O(\log n)$ bits of space. The first algorithm makes a single pass over a uniformly random permutation of the clauses, while the second makes two passes over an adversarially ordered stream. Both algorithms extend the snapshot estimation techniques of Saxena, Singer, Sudan, and Velusamy (SODA 2023, FOCS 2023) from Max-DICUT to Max-$k$SAT. 

    Our results show that allowing either random order or a second pass suffices to surpass the $1/\sqrt{2}\approx 0.7071$ approximation threshold established by Chou, Golovnev, and Velusamy (FOCS 2020) for classical one-pass streaming in adversarial order. In particular, the exponential quantum space advantage recently established by Wang and Yang (arXiv:2606.05366v2) does not persist in the random-order model.
    
    As a byproduct of our analysis, we improve the approximation ratio of Wang and Yang's one-pass quantum streaming algorithm from $0.7426$ to $0.7428$ while preserving its $O(\log^5 n)$ space complexity. 
\end{abstract}

\section{Introduction}

\subsection{Background}

In the streaming model, the input arrives as a sequence of items, and an algorithm processes it in one or a few passes using space much smaller than the input~\cite{AMS99,Mut05}. The standard setting is a single pass over a stream in adversarial order. Two natural relaxations, a uniformly random order and a constant number of passes, can change the complexity of a problem substantially, as already observed for selection and quantile estimation~\cite{GM09,MP80}. \vspace{3mm}

\noindent Max-$k$SAT is a constraint satisfaction problem (CSP): each clause is a disjunction of at most $k$ literals over $n$ Boolean variables, and the goal is to estimate $\OPT$, the maximum number of clauses that an assignment satisfies. Streaming approximation of CSPs has been studied extensively since the Max-Cut lower bounds of Kapralov, Khanna, and Sudan~\cite{KKS15} and Kapralov and Krachun~\cite{KK19}; see also~\cite{CGSVV22}. For Max-$k$SAT in one pass over an adversarial order, Chou, Golovnev, and Velusamy~\cite{CGV20} showed that $1/\sqrt2$ is the classical threshold: it can be approached in logarithmic space, and any fixed improvement requires $\Omega(\sqrt n)$ space. The relaxations matter for CSPs as well. For Max-DICUT, Saxena, Singer, Sudan, and Velusamy beat the one-pass adversarial threshold in logarithmic space with a random order or two passes~\cite{SSSV22}, and in one pass with $\widetilde O(\sqrt n)$ space~\cite{SSSV23}, by estimating snapshots that determine the value of an oblivious rounding in the sense of Feige and Jozeph~\cite{FJ15}. With more passes, lower bounds are known for Max-Cut~\cite{AKSY20}, and Fei, Minzer, and Wang~\cite{FMW26} proved a dichotomy for multi-pass streaming CSPs. \vspace{3mm}

\noindent Quantum streaming algorithms can use far less space than classical ones for some problems~\cite{Kal21,LeG06}. The classical CSP lower bounds reduce from one-way communication problems of Boolean Hidden Matching type, and such problems can have exponentially cheaper quantum protocols~\cite{GKKRW08}. Kallaugher, Parekh, and Voronova~\cite{KPV24} obtained an exponential quantum space advantage for Max-DICUT, building on the snapshots of~\cite{SSSV23}, and Wang and Yang~\cite{WY26} extended their approach to Max-$k$SAT, achieving ratio $0.7426$ in one pass with polylogarithmically many qubits. This raises two questions: whether the quantum ratio can be matched classically once the stream is randomly ordered or can be read twice, and whether classical certificates can in turn improve the quantum algorithm.

\subsection{Our result}

Our main result is that classical streaming algorithms for Max-$k$SAT that make one pass over a randomly ordered stream, or two passes over an adversarially ordered stream, achieve the same or a slightly better approximation ratio than the one-pass quantum streaming algorithm of Wang and Yang~\cite{WY26} for adversarially ordered streams: $0.7428$ versus $0.7426$. This does not contradict the exponential quantum space advantage established in~\cite{WY26}, which concerns a single pass over an adversarially ordered stream. Rather, it shows that the advantage is specific to that model: with a random order or a second pass, logarithmic classical space already achieves the same ratio.

\begin{thm}\label{thm:classical}
    Fix $k\ge2,\delta\in(0,1)$, and let $\rho=0.7428$. There are classical streaming algorithms for Max-$k$SAT in each of the following models:
    \begin{enumerate}[label=(\roman*)]
        \item one pass over a uniformly random permutation of the clauses;
        \item two passes over a fixed stream in adversarial order.
    \end{enumerate}
    For every instance $\Phi$ with $n$ variables and $m$ clauses, the output $Z$ satisfies
    \begin{align*}
        \prb[\rho\OPT(\Phi)\le Z\le\OPT(\Phi)]\ge1-\delta,
    \end{align*}
    where the probability is over the random order in~(i) and over the internal randomness of the algorithm in~(ii). If $m=\mathrm{poly}(n)$, the algorithms use $O(\log n)$ bits of space.
\end{thm}
\noindent The same profile also improves the one-pass adversarial order quantum algorithm. Replacing the scores of clauses of length three to five by pairwise lower bounds makes the certificate compatible with the quantum construction of Wang and Yang. 
\begin{thm}\label{thm:quantum}
    Fix $k\ge 2, \delta \in (0,1)$, and let $\rho=0.7428$. There is a one-pass quantum streaming algorithm for Max-kSAT over a fixed stream in adversarial order with the following property. For every instance $\Phi$ with $n$ variables and $m$ nonempty clauses, the output $Z$ satisfies
    \begin{align*}
        \prb[\rho\OPT(\Phi)\le Z\le\OPT(\Phi)]\ge1-\delta.
    \end{align*}
    If $m=\mathrm{poly}(n)$, the algorithm uses $O(\log^5 n\log (2/\delta))$ qubits of space.
\end{thm}

\noindent Our results also connect the search for better approximation ratios in the classical and quantum settings. Within the shared certificate framework, an improved classical ratio transfers to the quantum algorithm whenever a compatible pairwise certificate has positive slack at that ratio. Conversely, improvements to such a quantum certificate also yield improved classical guaranties.

\begin{table}[t]
\centering
\setlength{\tabcolsep}{5pt}
\begin{tabular}{@{}lllll@{}}
\toprule
    & \multicolumn{2}{c}{Previous work} & \multicolumn{2}{c}{This work}\\
\cmidrule(lr){2-3}\cmidrule(l){4-5}
    Model & Ratio & Space & Ratio & Space\\
\midrule
\multicolumn{5}{@{}l}{\textit{Classical} (space in bits)}\\
\addlinespace[2pt]
    One pass, adversarial order & $1/\sqrt2-\epsilon$~\cite{CGV20} & $O(\log n)$ & --- & ---\\
    & $1/\sqrt2+\epsilon$~\cite{CGV20} & $\Omega(\sqrt n)$ & & \\
    One pass, random order & $1/\sqrt2-\epsilon$~\cite{CGV20} & $O(\log n)$ & $\mathbf{0.7428}$ (Thm.~\ref{thm:classical}) & $O(\log n)$\\
    Two passes, adversarial order & $1/\sqrt2-\epsilon$~\cite{CGV20} & $O(\log n)$ & $\mathbf{0.7428}$ (Thm.~\ref{thm:classical}) & $O(\log n)$\\
\midrule
\multicolumn{5}{@{}l}{\textit{Quantum} (space in qubits)}\\
\addlinespace[2pt]
    One pass, adversarial order & $0.7426$~\cite{WY26} & $O(\log^5 n)$ & $\mathbf{0.7428}$ (Thm.~\ref{thm:quantum}) & $O(\log^5 n)$\\
    & $3/4+\gamma$~\cite{WY26} & $\Omega(n)$ & & \\
\bottomrule
\end{tabular}
\caption{Approximation ratios for Max-$k$SAT before and after this work. Here $\epsilon,\gamma>0$ are arbitrary constants and $1/\sqrt{2}\approx 0.7071$.}
\label{tab:summary}
\end{table}

\subsection{Related Work}

\noindent \textbf{Classical streaming approximation of constraint satisfaction problems.} Chou, Golovnev, and Velusamy~\cite{CGV20} determined tight approximation thresholds for Boolean Max-2CSPs in the classical one-pass streaming model with adversarially ordered constraints. For Max-2SAT, they gave logarithmic-space algorithms approaching $1/\sqrt2$ and proved that any fixed improvement beyond this threshold requires $\Omega(\sqrt n)$ space; the same threshold is tight for Max-$k$SAT for every $k\ge2$. Their results also separate Max-2SAT, which permits unary clauses, from Exact Max-2SAT, in which every clause has exactly two literals and the tight ratio is $3/4$. \vspace{3mm}

\noindent \textbf{Random-order and multiple-pass algorithms.} Saxena, Singer, Sudan, and Velusamy~\cite{SSSV22} studied streaming CSPs with randomly ordered constraints. Their algorithms for Max-DICUT use bias-based snapshots to connect local occurrence statistics with the expected value of an oblivious rounding rule. They showed how to estimate these snapshots using logarithmic space in both random-order one-pass and adversarial-order two-pass settings. \vspace{3mm}

\noindent \textbf{Quantum streaming approximation.} Kallaugher, Parekh, and Voronova~\cite{KPV24} gave a polylog-space one-pass quantum streaming algorithm for Max-DICUT with ratio $0.4844$, whereas classical algorithms need $\Omega(\sqrt n)$ space to beat $4/9$ in a single adversarially ordered pass. Wang and Yang~\cite{WY26} extended their snapshot-to-pseudo-snapshot approach to Max-$k$SAT and established a polylog-space one-pass quantum algorithm. Their approach combines weighted-bias rounding, a rationally verified snapshot certificate, and quantum estimation of a related pseudo-snapshot. The stated streaming guarantee is $0.7426$, supported by a static certificate with ratio $0.742694813$. \vspace{3mm}

\noindent \textbf{Quantum advantage in random order.} Bouland, Ding, and Jain~\cite{BDJ26} showed that exponential quantum space advantages are possible in randomly ordered streams: for the Code Intersection problem of Yamakawa and Zhandry~\cite{YZ24} and, in some parameter regimes, for Optimal Polynomial Intersection via a streaming version of Decoded Quantum Interferometry~\cite{JSW25}. They also note that the advantage of~\cite{KPV24} for Max-DICUT no longer holds in random order~\cite{SSSV22}. Whether quantum algorithms have a space advantage for Max-$k$SAT in random order at some ratio above $0.7428$ remains open.
 
\subsection{Technical overview}

Our classical algorithms combine the weighted-bias rounding of Wang and Yang~\cite{WY26} with the snapshot-estimation algorithms of Saxena, Singer, Sudan, and Velusamy~\cite{SSSV22} for Max-DICUT. Each short clause (of length at most a fixed cutoff $R$) is scored by its exact satisfaction probability under the rounding, and each long clause by a constant tail score that is valid under the same rounding distribution (Section~\ref{sec:certificate}). A uniform sample of short clauses, together with the exact occurrence counts of the sampled variables, estimates this score, and the positive margin of the certificate absorbs the sampling error (Section~\ref{sec:estimation}). In random order, the first short clauses of the stream already form a uniform sample; with two passes, reservoir sampling in the first pass and counting in the second pass replace the random order (Section~\ref{sec:algorithms}). The certificate is verified exactly in rational arithmetic (Appendix~\ref{sec:verification}). For Theorem~\ref{thm:quantum}, the scores of clauses of length three to five are replaced by pairwise lower bounds from the arithmetic-geometric mean inequality, which the one-pass estimator of Wang and Yang can evaluate; the same margin absorbs its estimation errors (Section~\ref{sec:quantum} and Appendix~\ref{sec:quantum-verification}).

\section{Preliminaries}\label{sec:prelim}

\textbf{Instances and value approximation.} Fix $k\ge2$. An instance $\Phi$ of Max-$k$SAT is a multiset of clauses on variables indexed by $[n]$, where each clause is a disjunction of at most $k$ literals; in particular, unary clauses are allowed. Identical clauses are counted with multiplicity and treated as distinct elements of $\Phi$, for instance by their positions in the stream. Write $\ell_+(v)=x_v$ and $\ell_-(v)=\neg x_v$. For a clause $C$ and $x\in\{0,1\}^n$, let $C(x)\in\{0,1\}$ indicate whether $x$ satisfies $C$, and let
\begin{align*}
    \Val_\Phi(x)=\sum_{C\in\Phi}C(x),\qquad \OPT(\Phi)=\max_{x\in\{0,1\}^n}\Val_\Phi(x).
\end{align*}
Let $m_r$ be the number of clauses of length $r$, and let $m=\sum_r m_r$. \vspace{3mm}

\noindent For $0\le\alpha\le1$, an $\alpha$-approximation with probability $1-\delta$ is an output $Z$ such that
\begin{align*}
    \prb[\alpha\OPT(\Phi)\le Z\le\OPT(\Phi)]\ge1-\delta.
\end{align*}

\noindent \textbf{Simplified instances.} A clause is \emph{simplified} if it is nonempty, does not contain a literal together with its negation, and uses each variable at most once; an instance is simplified if all of its clauses are. Given an instance $\Phi$, obtain $\Phi'$ by deleting repeated copies of a literal within each clause, deleting every clause that contains both $x_v$ and $\neg x_v$ for some $v$ (a tautology), and deleting empty clauses. Let $T$ be the number of deleted tautologies.

\begin{lem}\label{lem:simplify}
$\OPT(\Phi)=T+\OPT(\Phi')$. If $Z$ is an $\alpha$-approximation for $\Phi'$ with probability $1-\delta$, then $T+Z$ is an $\alpha$-approximation for $\Phi$ with probability $1-\delta$.
\end{lem}
\begin{proof}
    Deleting a repeated literal does not change whether a clause is satisfied; tautologies are satisfied by every assignment, and empty clauses by none. Hence $\Val_\Phi(x)=T+\Val_{\Phi'}(x)$ for every $x$, and $\OPT(\Phi)=T+\OPT(\Phi')$. On the event $\alpha\OPT(\Phi')\le Z\le\OPT(\Phi')$, using $\alpha\le1$,
    \begin{align*}
        \alpha\OPT(\Phi)\le T+\alpha\OPT(\Phi')\le T+Z\le T+\OPT(\Phi')=\OPT(\Phi). \qedhere
    \end{align*}
\end{proof}

\noindent From now on we assume that $\Phi$ is simplified. In particular, a clause of length $r$ has exactly $r$ distinct variables.

\section{Weighted-bias rounding and certificates}\label{sec:certificate}

By Lemma~\ref{lem:simplify}, it suffices to approximate $\OPT$ for the simplified instance, and throughout this section and the next $\Phi$ is simplified. A clause of length $r$ then has $r$ distinct variables, so under any rounding that sets the variables independently, its satisfaction probability is one minus the product of the failure probabilities of its literals. The expected number of satisfied clauses is then a sum of terms that each depend only on the signs and buckets of one clause, and we compare it with $\OPT(\Phi)$ through inequalities on single clauses. \vspace{3mm}

\noindent \textbf{A general finite profile.} We follow the rounding profile formulation of Wang and Yang~\cite{WY26}. Fix a target ratio $\rho\in(0,1)$, a cutoff $R\ge1$, a rational $a\in(0,1/2]$, positive rational weights $w_1,\ldots,w_R$, and rational endpoints
\begin{align*}
    -1=t_0<t_1<\cdots<t_L=1.
\end{align*}
Put $I_i=[t_i,t_{i+1})$ for $0\le i<L-1$ and $I_{L-1}=[t_{L-1},1]$. Each bucket has a rational probability $p_i\in[a,1-a]$. These are fixed before seeing the input or the sample. Clauses of length at most $R$ are called \emph{short}; the others are \emph{long}. Write
\begin{align*}
    M=\sum_{r=1}^R m_r,\qquad H=m-M,
\end{align*}
where $m_r=0$ for $r>k$. \vspace{3mm}

\noindent Let $P_v^{(r)}$ and $N_v^{(r)}$ denote the numbers of positive and negative occurrences of $v$ in length-$r$ clauses. Define
\begin{align}
    D_v&=\sum_{r=1}^R w_r(P_v^{(r)}+N_v^{(r)}),&
    J_v&=\sum_{r=1}^R w_r(P_v^{(r)}-N_v^{(r)}),\label{eq:bias}\\
    b_v&=J_v/D_v\quad(D_v>0),& b_v&=0\quad(D_v=0). \notag
\end{align}
Thus long clauses have zero incidence weight in the bias. Let $i(v)$ be the unique bucket containing $b_v$, and let $\calD_\Phi$ be the distribution of $X\in\{0,1\}^n$ in which the coordinates are independent and $\prb[X_v=1]=p_{i(v)}$. Define
\begin{align*}
    q_+(i)=p_i,\quad q_-(i)=1-p_i.
\end{align*}
For a clause $C=\bigvee_{j=1}^r\ell_{s_j}(v_j)$, the variables $v_1,\ldots,v_r$ are distinct, so the exact satisfaction probability of $C$ under $\calD_\Phi$ is
\begin{equation}\label{eq:f}
    f(C;\Phi)=1-\prod_{j=1}^r\bigl(1-q_{s_j}(i(v_j))\bigr).
\end{equation}
Choose a rational tail score $\beta$ satisfying
\begin{equation}\label{eq:beta}
    \rho<\beta\le1-(1-a)^{R+1}.
\end{equation}
We use the snapshot score
\begin{equation}\label{eq:score}
    S(\Phi)=\sum_{C:\,|C|\le R}f(C;\Phi)+\beta H.
\end{equation}

\noindent \textbf{Endpoint types and local certificates.} For signs $s\in \{+,-\}$ and $z\in \{0,1\}$, let $\chi_+ =1$, $\chi_- = -1$, and
\begin{align*}
    h_+(z) = z, \quad h_-(z) = 1-z.
\end{align*}
Thus, if a variable takes the value $z$, its literal of sign $s$ is true exactly when $h_s(z)=1$. An \emph{endpoint type} $\theta = (s, i, z)$ records a sign $s$, a bucket $i$, and a comparison bit $z$. In the proof of Theorem~\ref{thm:transfer}, $z$ is the value of the variable under a fixed optimal assignment; the comparison bit is used only in the analysis, not in the rounding rule. The certificate supplies nonnegative multipliers $\lambda_{i,z}^{\mathrm{lo}}, \lambda_{i,z}^{\mathrm{up}}$ and the endpoint correction
\begin{align*}
    e(\theta) = \frac{1}{2}\bigl[\lambda_{i,z}^{\mathrm{lo}} (t_i - \chi_s) + \lambda_{i,z}^{\mathrm{up}} (\chi_s - t_{i+1})\bigr].
\end{align*}
\begin{definition}[Local certificate]\label{def:local}
    For each $1\le r\le R$, let $\sigma_r >0$ be rational. A profile and its multipliers form a \emph{local certificate} for $\rho$ if, for every $1\le r\le R$ and every ordered tuple $\theta_j = (s_j, i_j, z_j)$, $1\le j\le r$, of endpoint types,
    \begin{equation}\label{eq:local}
        1- \prod_{j=1}^r \bigl(1- q_{s_j}(i_j)\bigr) + w_r \sum_{j=1}^r e(\theta_j) - \rho\, \ind\bigl[\exists j:\ h_{s_j}(z_j) = 1\bigr] \ge \sigma_r.
    \end{equation}
    Repeated types are allowed, since distinct variables may share the same sign, bucket, and comparison bit.
\end{definition}
\begin{thm}[Local-to-global transfer]\label{thm:transfer}
    Suppose that Definition~\ref{def:local} and \eqref{eq:beta} hold. For every simplified instance $\Phi$,
    \begin{equation}\label{eq:transfer}
        \rho \OPT (\Phi) + \Delta (\Phi) \le S(\Phi) \le \OPT (\Phi), \quad \Delta (\Phi) = \sum_{r=1}^R \sigma_r m_r + (\beta - \rho) H.
    \end{equation}
\end{thm}
\begin{proof}
    Fix an optimal assignment $x^*$ for the whole instance. Apply \eqref{eq:local} to each short clause with its actual signs and buckets and with comparison bits $z_j=x^*_{v_j}$; then $\ind[\exists j:\ h_{s_j}(z_j)=1]=C(x^*)$. For a variable $v$ with $i=i(v)$ and $z=x_v^*$, the total endpoint correction over the occurrences of $v$ in short clauses, including length weights, equals
    \begin{equation}\label{eq:Ev}
        E_v=\frac{1}{2}\left[\lambda^{\mathrm{lo}}_{i,z}(t_iD_v-J_v)
        + \lambda^{\mathrm{up}}_{i,z}(J_v-t_{i+1}D_v)\right].
    \end{equation}
    Indeed, the weighted number of these occurrences is $D_v$, and their weighted sign sum is $J_v$. Bucket membership gives $t_iD_v\le J_v\le t_{i+1}D_v$. Both multipliers are nonnegative, so $E_v\le0$. If $D_v=0$, both terms vanish. \vspace{3mm}

    \noindent Writing $A_{\rm short}=\sum_{|C|\le R}f(C;\Phi)$, summation of the local inequalities gives
    \begin{align*}
        A_{\rm short}-\rho\sum_{|C|\le R}C(x^*)+\sum_v E_v \ge\sum_{r=1}^R\sigma_r m_r.
    \end{align*}
    Since $\sum_v E_v\le0$, this yields $A_{\rm short}\ge\rho\sum_{|C|\le R}C(x^*)+\sum_{r=1}^R\sigma_rm_r$. For each long clause,
    \begin{align*}
        \beta\ge\rho C(x^*)+(\beta-\rho).
    \end{align*}
    Adding these inequalities proves the lower bound in \eqref{eq:transfer}. \vspace{3mm}

    \noindent For the upper bound, use the same distribution $\calD_\Phi$ for all clauses. Each literal has satisfaction probability at least $a$, and hence every long clause satisfies
    \begin{align*}
        \E_{X\sim\calD_\Phi}[C(X)]\ge1-(1-a)^{|C|}\ge1-(1-a)^{R+1}\ge\beta.
    \end{align*}
    Short clauses have exact expectation \eqref{eq:f}. Consequently,
    \begin{align*}
        S(\Phi)\le\E_{X\sim\calD_\Phi}[\Val_\Phi(X)]\le\OPT(\Phi).
    \end{align*}
    This also handles variables occurring only in long clauses, since their zero-bias convention still assigns probabilities in $[a,1-a]$.
\end{proof}

\noindent \textbf{The concrete certificate.} The following lemma is proved by exact rational verification in Appendix~\ref{sec:verification}.

\begin{lem}[Concrete certificate]\label{lem:numeric}
Let $\rho=1857/2500=0.7428$. The profile with
\begin{equation}\label{eq:concrete}
    L=3600,\quad R=5,\quad a=\frac{21}{100},\quad\beta=\frac34, \qquad
    (w_1,\ldots,w_5)=\left(\frac{33}{10},1,\frac{59}{100},\frac8{25},\frac15\right),
\end{equation}
together with the endpoints, probabilities, and multipliers in the ancillary file \texttt{certificate.json}, is a local certificate for $\rho$, with exact positive margins $\sigma_1,\ldots,\sigma_5$ recorded in \texttt{verification.json}. Their minimum is
\begin{equation}\label{eq:sigma}
    \sigma:=\min_{1\le r\le 5}\sigma_r=\frac{1454131985706318598767231370178563}{4\cdot10^{38}}>3.6353\times10^{-6}.
\end{equation}
Moreover, \eqref{eq:beta} holds, since
\begin{equation}\label{eq:tail-number}
    1-(1-a)^6=\frac{756912544479}{10^{12}}>\frac34>\rho.
\end{equation}
\end{lem}

\section{Estimating the score from short clauses}\label{sec:estimation}

By Theorem~\ref{thm:transfer}, every value between $S(\Phi)-\Delta(\Phi)$ and $S(\Phi)$ is a $\rho$-approximation of $\OPT(\Phi)$. The long-clause term $\beta H$ of the score is given by a counter. The short-clause term is a sum of $M$ scores $f(C;\Phi)$, which are determined by the whole instance through the biases and do not depend on which clauses are sampled. It can therefore be estimated from a uniform sample of short clauses, and the margin $\Delta(\Phi)$ absorbs the sampling error.

\begin{lem}[Concentration without replacement]\label{lem:concentration}
    Let $f_1,\ldots,f_M\in [0,1]$ be a fixed population, let $1\le K\le M$, and let $Q$ be a uniformly random $K$-subset of $[M]$. Then for every $\tau >0$,
    \begin{equation}\label{eq:concentration}
        \prb\Bigl[\Bigl|\frac{1}{K}\sum_{i\in Q}f_i -\mu\Bigr| > \tau\Bigr] \le 2e^{-2K\tau^2},
    \end{equation}
    where $\mu=\frac{1}{M}\sum_i f_i$.
\end{lem}
\begin{proof}
    By Hoeffding's inequality for sampling without replacement \cite[Proposition~1.2]{BM15},
    \begin{align*}
        \prb\Bigl[\frac{1}{K}\sum_{i\in Q}f_i -\mu > \tau\Bigr] \le e^{-2K\tau^2},\qquad
        \prb\Bigl[\mu - \frac{1}{K}\sum_{i\in Q}f_i > \tau\Bigr] \le e^{-2K\tau^2}.
    \end{align*}
    The claim follows by a union bound.
\end{proof}

\noindent When $M > K$, take a uniformly random sample $Q$ of $K$ short clauses, recover their scores $f(C;\Phi)$ exactly, and let
\begin{equation}\label{eq:estimator}
    \hat{S} = \frac{M}{K} \sum_{C\in Q} f(C; \Phi) + \beta H.
\end{equation}
The scores $f(C;\Phi)$ are determined by the whole instance and the fixed profile through the biases~\eqref{eq:bias}; they do not depend on which sample is drawn. Lemma~\ref{lem:concentration}, applied to the population of short-clause scores, therefore gives
\begin{equation}\label{eq:sample-error}
    \prb [|\hat{S} -S| > \tau M]\le 2e^{-2K\tau^2}.
\end{equation}
Only the sampled short clauses require endpoint statistics; the long contribution $\beta H$ is determined by a counter. If $M\le K$, we keep all short clauses and compute $S$ exactly.

\begin{lem}\label{lem:half}
    For every simplified instance $\Phi$, let
    \begin{align*}
        B_0=\sum_{r=1}^{R}m_r(1-2^{-r})+H(1-2^{-(R+1)}).
    \end{align*}
    Then $\frac{m}{2}\le B_0 \le \OPT(\Phi)$.
\end{lem}
\begin{proof}
    Let $\calU$ be the uniform distribution on $\{0,1\}^n$. A simplified clause of length $r$ has $r$ distinct variables, so under $\calU$ it is satisfied with probability $1-2^{-r}$. This is at least $1/2$, and at least $1-2^{-(R+1)}$ for a long clause. Thus
    \begin{align*}
        \frac{m}{2} \le B_0 \le \E_{X\sim\calU}[\Val_\Phi(X)]\le \OPT(\Phi). \qedhere
    \end{align*}
\end{proof}
\begin{thm}[Value estimate]\label{thm:value}
    Assume Definition~\ref{def:local} and \eqref{eq:beta}. Let
    \begin{align*}
        Z_\Phi =
        \begin{cases}
            \hat{S}-\tau M & M > K,\\
            S & M\le K.
        \end{cases}
    \end{align*}
    If $M>K$, then on the event $|\hat{S}-S|\le \tau M$,
    \begin{equation}\label{eq:value-sample}
        \rho \OPT(\Phi) + \Delta(\Phi) -2\tau M \le Z_\Phi \le \OPT(\Phi).
    \end{equation}
    If $M\le K$, then always
    \begin{equation}\label{eq:value-exact}
        \rho \OPT(\Phi) + \Delta(\Phi) \le Z_\Phi \le \OPT(\Phi).
    \end{equation}
\end{thm}
\begin{proof}
    If $M>K$ and $|\hat{S}-S|\le \tau M$, then $S-2\tau M\le \hat{S}-\tau M\le S$. Combining this with Theorem~\ref{thm:transfer} gives
    \begin{align*}
        \rho\OPT(\Phi)+\Delta(\Phi)-2\tau M\le S-2\tau M\le Z_\Phi\le S\le\OPT(\Phi).
    \end{align*}
    If $M\le K$, then $Z_\Phi=S$, and \eqref{eq:value-exact} is Theorem~\ref{thm:transfer}.
\end{proof}
\begin{cor}[Accuracy and sample size]\label{cor:accuracy}
    Let $\sigma_{\min}=\min_{1\le r\le R}\sigma_r$. For $0\le \epsilon < \rho$, take
    \begin{align*}
        \tau = \frac{\sigma_{\min}}{2}+\frac{\epsilon}{4}, \quad K\ge \frac{8\log(2/\delta)}{(\epsilon + 2\sigma_{\min})^2}.
    \end{align*}
    Then $Z_\Phi$ is a $(\rho-\epsilon)$-approximation with probability at least $1-\delta$.
\end{cor}
\begin{proof}
    If $M\le K$, Theorem~\ref{thm:value} gives $\rho\OPT(\Phi)\le\rho\OPT(\Phi)+\Delta(\Phi)\le Z_\Phi\le\OPT(\Phi)$ with probability one. Suppose $M>K$. The bound on $K$ gives $2e^{-2K\tau^2}\le\delta$, so by \eqref{eq:sample-error} the event $|\hat S-S|\le\tau M$ has probability at least $1-\delta$. Since $\beta>\rho$, we have $\Delta(\Phi)\ge\sigma_{\min}M$, and by Lemma~\ref{lem:half}, $M\le m\le 2\OPT(\Phi)$. Hence
    \begin{align*}
        -\epsilon \OPT(\Phi) \le -\frac{\epsilon}{2}M = \sigma_{\min}M-2\tau M \le \Delta(\Phi) -2\tau M,
    \end{align*}
    and \eqref{eq:value-sample} gives $(\rho-\epsilon)\OPT(\Phi)\le Z_\Phi\le\OPT(\Phi)$ on that event.
\end{proof}

\section{Classical streaming algorithms}\label{sec:algorithms}

In this section we return to a general input instance $\Phi$ with $m$ clauses. Let $\Phi'$ be its simplification and $T$ the number of tautologies (Lemma~\ref{lem:simplify}). The quantities $m_r, M, H, D_v, J_v, b_v, S,\hat{S}$, and $B_0$ of Sections~\ref{sec:certificate} and~\ref{sec:estimation} are those of $\Phi'$. Both algorithms take the profile and the parameters $K$ and $\tau$ of Corollary~\ref{cor:accuracy},  fixed before the stream.\vspace{3mm}

\noindent \textbf{Preprocessing.} Each incoming clause is simplified: repeated literals are removed, a tautology increments $T$ and is discarded, and an empty clause is discarded. Whether a clause becomes a short clause of $\Phi'$ therefore depends only on that clause. A surviving clause of length $r$ increments $m_r$ if $r\le R$ and $H$ otherwise. \vspace{3mm}

\noindent Let $\omega$ be the least common denominator of $w_1,\ldots,w_R$, and put $\bar w_r=\omega w_r\in\mathbb Z_{>0}$. For a tracked variable $v$, the algorithms maintain two integer counters
\begin{align*}
    W_v^+=\sum_{r=1}^R\bar w_rP_v^{(r)},\qquad W_v^-=\sum_{r=1}^R\bar w_rN_v^{(r)},
\end{align*}
so that $\omega D_v=W_v^++W_v^-$ and $\omega J_v=W_v^+-W_v^-$; the common factor $\omega$ does not change $b_v$. \emph{Processing} a short clause of length $r$ for a set $V$ of variables means adding $\bar w_r$ to $W_v^+$ for each literal $x_v$ of the clause with $v\in V$, and to $W_v^-$ for each literal $\neg x_v$ with $v\in V$. Long clauses are never processed, since they have zero incidence weight in~\eqref{eq:bias}. \vspace{3mm}

\noindent For a set $Q$ of stored short clauses, let $V_Q$ be the set of variables appearing in $Q$, so $|V_Q|\le R|Q|$. Once the counters of $V_Q$ equal their full-instance values, the algorithm computes $b_v$ and $i(v)$ for every $v\in V_Q$, hence $f(C;\Phi')$ for every $C\in Q$, and outputs $T+\max\{B_0, Z_{\Phi'}\}$ with $B_0$ from Lemma~\ref{lem:half} and $Z_{\Phi'}$ as in Theorem~\ref{thm:value}. If $M>K$, then $Z_{\Phi'}=\hat S-\tau M$ with $\hat S$ from~\eqref{eq:estimator}; if $M\le K$, the set $Q$ contains every short clause, and $Z_{\Phi'}=S=\sum_{C\in Q}f(C;\Phi')+\beta H$.

\subsection{One-pass random order algorithm}
\begin{algorithm}{Random order Max-$k$SAT}\label{alg:random}
    \noindent \textbf{Input:} The clauses of $\Phi$ in a uniformly random order.
\begin{enumerate}[label=\arabic*.]
    \item Put $\sigma_{\rm min}=\min_{1\le r\le R} \sigma_r$ and fix $\tau, K$ according to Corollary~\ref{cor:accuracy}.
    \item Run Algorithm 2, with $K$ and let $(\hat{S}, M, T, B_0)$ be its output.
    \item If $M\le K$, let $Z_{\Phi'}=\hat{S}=S$; otherwise, let $Z_{\Phi'}=\hat{S}-\tau M$.
\end{enumerate}
    \noindent \textbf{Output:} $T+\max\{B_0, Z_{\Phi'}\}$
\end{algorithm}

\begin{algorithm}{Random order estimate score}\label{alg:estimate}
    \noindent \textbf{Input:} The clauses of $\Phi$ in a uniformly random order, the fixed profile, and an integer capacity $K$.
\begin{enumerate}[label=\arabic*.]
    \item Apply the preprocessing to every clause of the stream. Store the first $K$ short clauses in $Q$, or all of them if fewer than $K$ arrive.
    \item When the $K$th short clause is stored or the stream ends, process every clause of $Q$ for $V_Q$. Over the remainder of the stream, process every short clause for $V_Q$.
    \item After the stream ends, compute the following:
    \begin{itemize}
        \item for every $v\in V_Q$, the bias $b_v$ and its bucket $i(v)$,
        \item for every $C\in Q$, the score $f(C;\Phi')$.
    \end{itemize}
\end{enumerate}
    \noindent \textbf{Output:} $(\hat{S},M,T,B_0)$, where $\hat S=\frac{M}{|Q|}\sum_{C\in Q}f(C;\Phi')+\beta H$ with $|Q|=\min\{K,M\}$ and the first term is $0$ if $Q$ is empty.
\end{algorithm}

\subsection{Two-pass adversarial order algorithm}

\begin{algorithm}{Two passes adversarial order Max-$k$SAT}\label{alg:two-pass}
    \noindent \textbf{Input:} Fixed ordered clauses of $\Phi$.
    \begin{enumerate}[label=\arabic*.]
        \item Fix $\sigma_{\rm min},\tau$, and $K$ as in step 1 of Algorithm 1.
        \item In the first pass, apply the preprocessing and run reservoir sampling~\cite{Vit85} on the short clauses: the $j$th short clause is stored in slot $j$ if $j\le K$; otherwise draw $J$ uniformly from $\{1,\ldots,j\}$ and replace the clause in slot $J$ exactly when $J\le K$. Let $Q$ be the reservoir after the first pass.
        \item If $M\le K$, process every clause of $Q$ for $V_Q$. Otherwise, read the stream a second time, simplify each clause in the same way, and process every short clause for $V_Q$. The counts $T,m_r$, and $H$ are not updated in this pass.
        \item Compute $\hat{S}$ and $B_0$ as in step 3 and the output of Algorithm 2, and $Z_{\Phi'}$ as in step 3 of Algorithm 1.
    \end{enumerate}
    \textbf{Output:} $T+\max\{B_0, Z_{\Phi'}\}$
\end{algorithm}

\subsection{Space complexity and proof of Theorem~\ref{thm:classical}}

\begin{lem}\label{lem:space}
With the profile data treated as part of the algorithm, Algorithms~\ref{alg:random} and~\ref{alg:two-pass} use
\begin{equation}\label{eq:space}
    O\bigl(RK(\log n+\log m)+k\log n\bigr)
\end{equation}
bits.
\end{lem}
\begin{proof}
    The set $Q$ contains at most $K$ short clauses, hence at most $RK$ literals, which take $O(RK\log n)$ bits, and $|V_Q|\le RK$. Each counter $W_v^\pm$ is an integer at most $\max_r\bar w_r\cdot m$, since a simplified clause contains $v$ at most once, and so uses $O(\log m)$ bits; so do $T$, $m_1,\ldots,m_R$, $H$, the reservoir index $j$, and the draw $J$. Simplifying one incoming clause uses $O(k\log n)$ bits. \vspace{3mm}

    \noindent For $v\in V_Q$ we have $D_v>0$, and bucket lookup decides whether $b_v\in I_i$ by comparing $W_v^+-W_v^-$ with $t_i(W_v^++W_v^-)$ and $t_{i+1}(W_v^++W_v^-)$, which is an integer comparison after multiplying by the fixed denominators of the endpoints. Every score $f(C;\Phi')$ is a product of at most $R$ probabilities from a fixed finite set of rationals, so all scores share a fixed common denominator. Hence the sum of the scores over $Q$, the estimate $\hat S$, the term $\tau M, B_0$, and $Z_{\Phi'}$ need only accumulators of $O(\log K+\log m)$ bits beyond fixed constants. The stream is never stored, and the two passes of Algorithm~\ref{alg:two-pass} reuse the same memory.
\end{proof}

\begin{proof}[Proof of Theorem~\ref{thm:classical}]
    Let $\rho=0.7428$ and use the certificate of Lemma~\ref{lem:numeric}; it satisfies Definition~\ref{def:local} and~\eqref{eq:beta}, with $\sigma_{\min}=\sigma$ from~\eqref{eq:sigma}. Take $\epsilon=0$ in Corollary~\ref{cor:accuracy}, that is, $\tau=\sigma/2$ and
    \begin{align*}
        K=\Bigl\lceil\frac{2\log(2/\delta)}{\sigma^2}\Bigr\rceil.
    \end{align*}

    \noindent We show that in both models $Q$ is a uniformly random $\min\{K,M\}$-subset of the short clauses of $\Phi'$ and that $f(C;\Phi')$ is computed exactly for every $C\in Q$. Then $\hat S=S(\Phi')$ if $M\le K$, and $\hat S$ is the estimator~\eqref{eq:estimator} if $M>K$, so the algorithm computes the value $Z_{\Phi'}$ of Theorem~\ref{thm:value}. \vspace{3mm}
 
    \noindent \emph{Algorithm 1.} Preprocessing acts on each clause separately, so a uniformly random order of the input clauses induces a uniformly random order of the short clauses of $\Phi'$, and $Q$, the first $\min\{K,M\}$ of them, is a uniformly random subset. When $Q$ is complete, every short clause read so far lies in $Q$, while long clauses, tautologies, and empty clauses do not contribute to the counters. Processing $Q$ therefore accounts for all earlier occurrences of the variables of $V_Q$ in short clauses, and every later short clause is processed in step~2 of Algorithm~\ref{alg:estimate}. Thus the counters of $V_Q$ end with their full-instance values for every input order. In particular, the computed scores do not depend on the order, so they form the fixed population of Lemma~\ref{lem:concentration}. \vspace{3mm}
 
    \noindent \emph{Algorithm 3.} If $M\le K$, the reservoir holds every short clause, and processing $Q$ gives the exact counters. Otherwise, for every $j\ge K$, after the $j$th short clause the reservoir is a uniformly random $K$-subset of the first $j$ short clauses. This depends only on the positions of the short clauses, so it holds for every input order fixed in advance. The set $V_Q$ is fixed before the second pass, which processes every short clause, so the counters of $V_Q$ end with their full-instance values. \vspace{3mm}
 
    \noindent By Corollary~\ref{cor:accuracy}, $Z_{\Phi'}$ is a $\rho$-approximation for $\Phi'$ with probability at least $1-\delta$, over the random order in Algorithm 1 and over the draws $J$ in Algorithm 3. When $\rho \OPT(\Phi') \le Z_{\Phi'}\le \OPT(\Phi')$, then also $\rho \OPT(\Phi') \le \max\{B_0,Z_{\Phi'}\}\le \OPT(\Phi')$ since $B_0\le \OPT(\Phi')$ by Lemma~\ref{lem:half}. By Lemma~\ref{lem:simplify}, the output $T+\max\{B_0,Z_{\Phi'}\}$ is a $\rho$-approximation for $\Phi$ with the same probability. Finally, $R=5$, and $K$ depends only on $\delta$ and the certificate. By Lemma~\ref{lem:space}, the space is therefore $O(\log n+\log m+k\log n)$ bits, which is $O(\log n)$ for fixed $k$ when $m =\mathrm{poly}(n)$.
\end{proof}

\section{A one-pass quantum extension}\label{sec:quantum}

We now prove Theorem~\ref{thm:quantum} by applying the quantum construction of Wang and Yang to the profile of Lemma~\ref{lem:numeric}. Their snapshot estimator uses one-endpoint and two-endpoint counts. To obtain a score of this form, we replace the exact scores of clauses of length three to five by pairwise lower bounds. Throughout this section, $\rho, \beta, \sigma$ and the certificate data are those of Lemma~\ref{lem:numeric}.

\subsection{A pairwise score}

Write $\xi=(s,i)$ for a literal label and put $\eta_\xi=1-q_s(i)$, the probability that the literal is false under the rounding. For $r\in\{3,4,5\}$, let $N_r=\binom r2$ and define
\begin{align*}
    \zeta_r(\xi)=
    \begin{cases}
        \eta_\xi^2, & r=4,\\
        10^{-30}\left\lceil10^{30}\sqrt{\eta_\xi^r}\right\rceil,
        & r\in\{3,5\}.
    \end{cases}
\end{align*}
These numbers are rational and satisfy $\zeta_r(\xi)\ge\eta_\xi^{r/2}$. The ceiling can be computed exactly by integer square-root comparisons. Set
\begin{equation}\label{eq:quantum-surrogate}
    H_r(\xi_1,\ldots,\xi_r)
    =1-\frac1{N_r}\sum_{1\le j<t\le r}
    \zeta_r(\xi_j)\zeta_r(\xi_t).
\end{equation}
For $r=1,2$, let $g_r(\xi_1,\ldots,\xi_r) =1-\prod_{j=1}^r\eta_{\xi_j}$; for $3\le r\le5$, let $g_r=H_r$. A \emph{bucket map} $\iota$ assigns a bucket $\iota(v)\in\{0,\ldots,L-1\}$ to each variable $v$ of a simplified instance, and every clause containing $v$ uses this bucket. Given a bucket map, define
\begin{equation}\label{eq:quantum-score}
    S_{\mathrm q}(\Phi;\iota)
    =\sum_{C:\,|C|\le5}
    g_{|C|}\bigl((s_j,\iota(v_j))_{j=1}^{|C|}\bigr)+\beta H.
\end{equation}
With $\iota(v)=i(v)$ for every $v$, this differs from the score
$S(\Phi)$ of~\eqref{eq:score} only for clauses of length three to five.
 
\begin{lem}[Pairwise lower bound]\label{lem:quantum-upper}
    For every $r\in\{3,4,5\}$ and every choice of labels,
    \begin{align*}
        H_r(\xi_1,\ldots,\xi_r)
        \le1-\prod_{j=1}^r\eta_{\xi_j}.
    \end{align*}
Consequently, $S_{\mathrm q}(\Phi;\iota)\le\OPT(\Phi)$ for
every bucket map $\iota$.
\end{lem}

\begin{proof}
    Each index appears in $r-1$ unordered pairs, so
    \begin{align*}
        \prod_{j<t}(\eta_{\xi_j}\eta_{\xi_t})^{r/2} =\left(\prod_j\eta_{\xi_j}\right)^{N_r}.
    \end{align*}
    The arithmetic--geometric mean inequality therefore gives
    \begin{align*}
        \prod_j\eta_{\xi_j} \le\frac1{N_r}\sum_{j<t}(\eta_{\xi_j}\eta_{\xi_t})^{r/2} \le\frac1{N_r}\sum_{j<t}\zeta_r(\xi_j)\zeta_r(\xi_t).
    \end{align*}
    For the second claim, round the variables independently using $p_{\iota(v)}$. Short scores are at most the corresponding satisfaction probabilities, and each long clause has satisfaction probability at least $1-(79/100)^6\ge\beta$ by~\eqref{eq:tail-number}. Summing and bounding the expected value by $\OPT(\Phi)$ proves the claim.
\end{proof}

\begin{lem}[Pairwise certificate]\label{lem:quantum-certificate}
    For $1\le r\le5$ and every ordered tuple $\theta_j=(s_j,i_j,z_j)$, put $\xi_j=(s_j,i_j)$ and $o=\max_j h_{s_j}(z_j)$. Then
    \begin{equation}\label{eq:quantum-local}
        g_r(\xi_1,\ldots,\xi_r)
        +w_r\sum_{j=1}^r e(\theta_j)-\rho o\ge\sigma.
    \end{equation}
\end{lem}

\noindent The exact verification of this additional certificate inequality is
given in Appendix~\ref{sec:quantum-verification}. The length-one and
length-two scores are unchanged, so only lengths three to five need a new check.

\subsection{The margin under perturbed buckets}
 
Put
\begin{align*}
    C_{\mathrm b}
    =\frac12\left(\max_{1\le r\le5}rw_r\right)
    \left(\max_{i,z}
    (\lambda_{i,z}^{\mathrm{lo}}+\lambda_{i,z}^{\mathrm{up}})\right).
\end{align*}
For the multipliers of \texttt{certificate.json}, the checker \texttt{verify\_\allowbreak quantum\_\allowbreak surrogate.py} computes the exact value of $C_{\mathrm b}$, and $C_{\mathrm b}<0.8091$. By~\eqref{eq:quantum-local}, the local inequality of every clause of length at most five holds with margin $\sigma$, and $\beta-\rho=0.0072>\sigma$.

\begin{lem}[Noisy-bucket score]\label{lem:quantum-noisy}
    Let $\epsilon\ge0$ and let $\Phi$ be simplified, with $m$ clauses. If
    \begin{align*}
        t_{\iota(v)}-\epsilon\le b_v
        \le t_{\iota(v)+1}+\epsilon
    \end{align*}
for every variable, then
\begin{equation}\label{eq:quantum-noisy}
    \rho\OPT(\Phi)+\sigma m-C_{\mathrm b}\epsilon m
    \le S_{\mathrm q}(\Phi;\iota)\le\OPT(\Phi).
\end{equation}
\end{lem}
\begin{proof}
    Fix an optimal assignment $x^*$. Apply~\eqref{eq:quantum-local} to each
    clause of length at most five, with its signs, the buckets $\iota(v_j)$, and $z_j=x^*_{v_j}$, and sum as in the proof of Theorem~\ref{thm:transfer}. For a variable $v$ with $i=\iota(v)$, we have $t_iD_v-J_v\le\epsilon D_v$ and $J_v-t_{i+1}D_v\le\epsilon D_v$, so its correction~\eqref{eq:Ev} is at most
    \begin{align*}
        \frac{\epsilon}{2}
        (\lambda_{i,z}^{\mathrm{lo}}+\lambda_{i,z}^{\mathrm{up}})D_v.
    \end{align*}
    Since $\sum_vD_v=\sum_{r=1}^5rw_rm_r
    \le m\max_{r\le5}rw_r$, the total correction is at most
    $C_{\mathrm b}\epsilon m$. Each long clause contributes
    $\beta\ge\rho C(x^*)+\sigma$. These bounds prove the lower inequality;
    Lemma~\ref{lem:quantum-upper} proves the upper inequality.
\end{proof}

\subsection{Quantum estimation and the resulting algorithm}
 
For $r=3,4,5$, the score~\eqref{eq:quantum-surrogate} has the
coefficient form of~\cite[Definition~3]{WY26}, with constant term $1$, zero one-endpoint coefficients, and two-endpoint coefficients
$-\zeta_r(\xi)\zeta_r(\xi')/N_r$ for each position pair.
The weights may be scaled to the positive integers
$(330,100,59,32,20)$; this leaves the weighted biases unchanged. Dividing the corresponding multipliers by the same factor preserves their products with the weights. \vspace{3mm}
 
\noindent We use the constructions and proofs of~\cite[Lemmas~3--4]{WY26}
with these fixed parameters. Their coordinate estimates and error
bounds require a fixed number of buckets, fixed positive rational
weights, and fixed score coefficients; the coefficients may have
either sign. Thus their proofs apply to~\eqref{eq:quantum-score}.
The credit $\beta H$ is counted exactly.

\begin{proof}[Proof of Theorem~\ref{thm:quantum}]
    If $m=0$, return zero. Otherwise, simplify each arriving clause as in Section~\ref{sec:prelim}, count tautologies in $T$, and let $\Phi'$ contain the surviving clauses. Put $m'=|\Phi'|$. Since the input clauses are nonempty, $m=m'+T$. \vspace{3mm}

    \noindent For a fixed precision $\epsilon>0$, let $\iota_\epsilon$
    be the bucket map obtained from the clipped, perturbed biases in~\cite{WY26}. It satisfies the hypothesis of Lemma~\ref{lem:quantum-noisy}. Let $S_{\mathrm{ps}}$ denote the corresponding pseudo-snapshot score, including $\beta H$. The snapshot-closeness proof and the fixed score coefficients give a fixed rational constant $C_{\mathrm p}>0$ such that
    \begin{align*}
        |S_{\mathrm{ps}}-S_{\mathrm q}(\Phi';\iota_\epsilon)|
        \le C_{\mathrm p}\epsilon m
    \end{align*} 
    with probability $1-O(\epsilon)$. The quantum estimator gives $\widehat S_{\le5}$ with
    \begin{align*}
        |\widehat S_{\le5}-(S_{\mathrm{ps}}-\beta H)|
        \le\epsilon m
    \end{align*}
    with probability at least $15/16$, using $O_\epsilon(\log^5(n+m))$ qubits and the same order of classical bits. These are the conclusions of the proofs of \cite[Lemma~3, equation~(7), and Lemma~4]{WY26} for the present coefficient arrays. \vspace{3mm}
    
    \noindent Set $C_*=C_{\mathrm b}+2C_{\mathrm p}+2$. Choose a fixed rational $\epsilon\in(0,1/100]$ small enough that $C_*\epsilon\le\sigma$ and that the snapshot-closeness event has probability at least $15/16$. One trial returns
    \begin{align*}
        Y=\max\{0,\widehat S_{\le5}+\beta H -(C_{\mathrm p}+1)\epsilon m \}.
    \end{align*}
    With probability at least $7/8$, the two estimation events hold, and Lemma~\ref{lem:quantum-noisy} implies
    \begin{equation}\label{eq:quantum-trial}
        \rho\OPT(\Phi')+\sigma m'-C_*\epsilon m
        \le Y\le\OPT(\Phi').
    \end{equation}
    The lower bound uses $m'\le m$; clipping at zero preserves both inequalities. As $\OPT(\Phi)=T+\OPT(\Phi')$ and $1-\rho\ge\sigma$,
    \begin{align*}
        T+Y-\rho\OPT(\Phi)
        \ge\sigma m'+(1-\rho)T-C_*\epsilon m \ge(\sigma-C_*\epsilon) m \ge 0.
    \end{align*}
    The upper bound follows from $Y\le\OPT(\Phi')$.
    Run an odd number $O(\log(2/\delta))$ of independent trials in
    parallel and return $T+\operatorname{median}(Y_1,Y_2,\ldots)$. A Chernoff bound proves the required success probability. The $m=\mathrm{poly}(n)$ give the stated space bound.
\end{proof}

\begin{rem}\label{rem:quantum-range}
    Theorem~\ref{thm:quantum} raises the one-pass quantum guarantee of~\cite{WY26} for Max-$k$SAT from $0.7426$ to $0.7428$, which also exceeds their static snapshot constant $0.742694813$. By~\cite[Theorem~2]{WY26}, a $(0.75+\gamma)$-approximation requires $\Omega(n)$ qubits for every $k\ge2$. Hence the best ratio of one-pass quantum algorithms with polylogarithmic space lies in $[0.7428,3/4]$. The numerical values in this remark are recomputed by the checker described at the end of Appendix~\ref{sec:quantum-verification}. \vspace{3mm}
 
    \noindent The margin $\sigma$ is larger than the estimation errors require. For every $\alpha<\rho+\sigma\approx0.74280364$, the proof above with $\alpha$ in place of $\rho$, $\sigma-(\alpha-\rho)$ in place of $\sigma$, and a correspondingly smaller $\epsilon$ gives an $\alpha$-approximation. The same holds for Theorem~\ref{thm:classical}: with $\tau<\sigma/2$ and $2e^{-2K\tau^2}\le\delta$, Theorem~\ref{thm:value} and~\eqref{eq:sample-error} give $Z_{\Phi'}\ge(\rho+\sigma-2\tau)\OPT(\Phi')$ with probability at least $1-\delta$, since $\Delta(\Phi')-2\tau M\ge(\sigma-2\tau)m'\ge(\sigma-2\tau)\OPT(\Phi')$. In both cases the constants grow as the ratio approaches $\rho+\sigma$, where no margin is left to absorb the errors. \vspace{3mm}
 
    \noindent The profile itself limits such improvements. Let $\Phi$ consist of four copies of $\neg x_1\vee\neg x_2$, three copies of $x_1\vee x_2$, and the clause $\neg x_2$, so that $\OPT(\Phi)=8$. All clauses are short, so $S(\Phi)$ equals the expected number of clauses satisfied by the rounding of Lemma~\ref{lem:numeric}, which is $0.742843\ldots\cdot\OPT(\Phi)$, and $S_{\mathrm q}(\Phi;i)$ is at most this value by Lemma~\ref{lem:quantum-upper}. Hence Theorem~\ref{thm:transfer} and Lemma~\ref{lem:quantum-noisy} cannot hold for this profile with any ratio above $0.742844$ in place of $\rho$.
\end{rem}

\section*{AI disclosure}

ChatGPT 6 Astra (OpenAI) and Claude Opus 5.5 (Anthropic) were used for proof development, finding and verifying the certificate, and writing verification code. In particular, they assisted in extending our main theorem from Max-2SAT to Max-$k$SAT. The authors verified the certificate independently. The authors take full responsibility for the content of this paper.

\section*{Acknowledgments}
This work is supported by JSPS KAKENHI grants JP24H00071 and JP25K24674, MEXT Q-LEAP grant JPMXS0120319794, JST ASPIRE grant JPMJAP2302, and JST CREST grant JPMJCR24I4. 
\appendix

\section{Exact verification of the concrete certificate}\label{sec:verification}

\subsection{A finite convex-hull verifier}

Each endpoint type $\theta=(s,i,z)$ has coordinates $(u,e,o)$ with $u=1-q_s(i)\in[0,1]$, $e=e(\theta)$, and $o=h_s(z)$. An $r$-tuple is summarized by
\begin{align*}
    (X,Y,o)=\left(\prod_{j=1}^r u_j,\ \sum_{j=1}^r e_j,\ \bigvee_{j=1}^r o_j\right).
\end{align*}
For each fixed truth bit $o$, let $A_{r,o}$ be the set of attainable pairs $(X,Y)$. The local slack in \eqref{eq:local} is the linear functional
\begin{equation}\label{eq:linear-slack}
    1-X+w_rY-\rho o.
\end{equation}
 
\noindent For a finite set $A\subset\mathbb R^2$, write $\mathcal L(A)$ for the vertices of its lower convex hull: at each first coordinate in the convex hull's domain, this is the lower boundary. For coincident first coordinates, only the smallest second coordinate is needed. Every point $(x,y)\in A$ has a convex combination of vertices $(\bar x,\bar y)$ with $\bar x=x$ and $\bar y\le y$.
 
\begin{lem}[Exactness of hull propagation]\label{lem:hull}
Set $V_{1,o}=\mathcal L(A_{1,o})$. Given $V_{r,0},V_{r,1}$, form
\begin{align*}
    B_{r+1,0}&=V_{r,0}\star V_{1,0},\\
    B_{r+1,1}&=(V_{r,0}\star V_{1,1})\cup(V_{r,1}\star V_{1,0})
    \cup(V_{r,1}\star V_{1,1}),
\end{align*}
where $A\star B=\{(xu,y+e):(x,y)\in A,\ (u,e)\in B\}$, and set $V_{r+1,o}=\mathcal L(B_{r+1,o})$. For every $r,o$ and every $w\ge0$,
\begin{align*}
    \min_{(X,Y)\in A_{r,o}}(-X+wY)=\min_{(X,Y)\in V_{r,o}}(-X+wY).
\end{align*}
Thus the recurrence checks every local inequality~\eqref{eq:local}, including those with repeated endpoint types.
\end{lem}
\begin{proof}
We maintain two invariants separately for each truth bit: the retained vertices are attainable, and every attainable point is vertically above a convex combination of retained vertices with the same first coordinate. They hold for $r=1$ by the definition of the lower hull. \vspace{3mm}
 
\noindent Fix an attainable $(X,Y)\in A_{r,o}$ and endpoint $(u,e)\in A_{1,o'}$. By induction, replace $(X,Y)$ by a dominating convex combination. The map
\begin{align*}
    (x,y)\longmapsto(ux,y+e)
\end{align*}
keeps first coordinates equal and cannot reverse the inequality in the second coordinate. It gives a convex combination of joins involving retained old vertices and the original endpoint. Next, for each fixed old vertex $(x,y)$, replace the endpoint by its dominating convex combination in $V_{1,o'}$. The map
\begin{align*}
    (u',e')\longmapsto(xu',y+e')
\end{align*}
has the same preservation property. All resulting joins have truth bit $o\vee o'$. Taking their union and then its lower hull preserves domination. Every new vertex is one of the attainable joins, so attainability is preserved as well. \vspace{3mm}
 
\noindent Finally, $-X+wY$ does not increase when replacing a point by a same-$X$, no-higher-$Y$ convex combination, because $w\ge0$. Its value on that combination is an average of values at retained vertices, one of which is no larger. The reverse inequality follows because every retained vertex is attainable.
\end{proof}
 
\noindent The checker \texttt{verify.py} represents endpoint failure probabilities with a common positive denominator $Q$, and corrections with denominator $E$. At length $r$, it stores integer coordinates $(Q^rX,EY)$. Joins multiply first coordinates and add second coordinates. The orientation test used to build a lower hull is an exact integer cross product. Consequently no numerical tolerance enters either the hull decisions or the final rational bounds. The recurrence is finite; no polynomial bound on its running time is needed for the streaming-space theorem.

\subsection{The certificate data}
The ancillary file \texttt{certificate.json} stores the endpoints, probabilities, and multipliers of the concrete profile~\eqref{eq:concrete}. These data, rather than the optimizer that produced them, define the certificate in this paper. The checker \texttt{verify.py} reads this file and writes its results to \texttt{verification.json}; the commands that reproduce them are in the ancillary file \texttt{README.md}.
 
\begin{proof}[Proof of Lemma~\ref{lem:numeric} by exact verification]
The checker validates interval coverage, strict endpoint ordering and adjacency, the probability range, positivity of the weights, and nonnegativity of all $4L=14{,}400$ multipliers. It constructs all $4L$ endpoint types and uses Lemma~\ref{lem:hull} to obtain the exact minimum slack for both comparison truth values at each length $1,\ldots,5$. All ten minima are positive; their minimum is the rational $\sigma$ in \eqref{eq:sigma}, and Table~\ref{tab:slack} lists the minima for each length. The tail inequality \eqref{eq:tail-number} follows by rational exponentiation. \vspace{3mm}
 
\noindent As implementation crosschecks, the checker independently enumerates all $(4L)^2=207{,}360{,}000$ ordered binary types and obtains the same minima. It also compares the recurrence with full enumeration through length five on a small deterministic subset of endpoint types. These crosschecks support implementation reliability; Lemma~\ref{lem:hull}, rather than a partial enumeration, proves coverage of the full high-arity type sets.
\end{proof}
 
\begin{table}[ht]
\centering
\caption{Minimum local slack over both comparison truth values. Decimal entries are rounded displays; the checker uses exact rationals.}
\label{tab:slack}
\begin{tabular}{@{}cr@{}}
\toprule
Clause length & Minimum slack\\
\midrule
1 & $5.27993258464\times10^{-6}$\\
2 & $3.63532996427\times10^{-6}$\\
3 & $0.00888473085768$\\
4 & $0.0132490357200$\\
5 & $0.0477289897278$\\
$\ge6$ & $\beta-\rho=0.0072$\\
\bottomrule
\end{tabular}
\end{table}
 
\begin{cor}[Certified all-instance score]\label{cor:score}
For every simplified Max-$k$SAT instance $\Phi$, with arbitrary $k\ge2$,
\begin{equation}\label{eq:concrete-score}
    \rho\OPT(\Phi)+\sigma m\le S(\Phi)\le\OPT(\Phi).
\end{equation}
More precisely, \eqref{eq:transfer} holds with the length-specific margins of Lemma~\ref{lem:numeric}.
\end{cor}
\begin{proof}
Apply Theorem~\ref{thm:transfer}. Each short margin is at least $\sigma$, and $\beta-\rho=0.0072>\sigma$, so $\Delta(\Phi)\ge\sigma(M+H)=\sigma m$.
\end{proof}

\subsection{The pairwise certificate of Section~\ref{sec:quantum}}\label{sec:quantum-verification}

This subsection proves Lemma~\ref{lem:quantum-certificate}. The profile and multipliers are those of Lemma~\ref{lem:numeric}; only the scores of clauses of length three to five change.
 
Fix a final clause length $r\in\{3,4,5\}$ and put $N_r=\binom r2$.
Associate to an endpoint type $\theta=(s,i,z)$ the truth bit
$h_s(z)$ and the point
\begin{align*}
    \left(\zeta_r(s,i), \frac{\zeta_r(s,i)^2}{2N_r}+w_re(\theta)\right).
\end{align*}
For a tuple of $j$ endpoints, write $(U,V)$ for the sum of these points. When $j=r$, its local slack is
\begin{equation}\label{eq:quantum-hull-objective}
    F_o(U,V)=1-\rho o+V-\frac{U^2}{2N_r},
\end{equation}
where $o$ is the OR of its endpoint truth bits. The transformation is fixed using $r$ while $j$ ranges from $1$ to $r$.
 
\begin{lem}[Exactness of additive hull propagation]
    \label{lem:quantum-hull}
    For each truth bit, retain the lower hull of the endpoint points. To append an endpoint, add the corresponding point coordinates, combine truth bits by OR, and take the lower hull separately for each resulting truth bit. After $r$ steps, minimizing \eqref{eq:quantum-hull-objective} over the retained vertices gives its minimum over all ordered $r$-tuples of endpoint types.
\end{lem}
\begin{proof}
As in Lemma~\ref{lem:hull}, every retained vertex is attainable,
and every attainable point lies vertically above a convex
combination of retained vertices with the same first coordinate.
These properties are preserved by addition: replace each summand
by its dominating convex combination, add the combinations, and
then take the lower hull. Unions are taken only among sums with
the same resulting truth bit. \vspace{3mm}
 
\noindent The function $F_o$ is concave and increasing in its second
coordinate. If an attainable point $p$ lies above
$q=\sum_a\mu_av_a$ with the same first coordinate, then
\begin{align*}
    F_o(p)\ge F_o(q)\ge\sum_a\mu_aF_o(v_a)
    \ge\min_a F_o(v_a).
\end{align*}
Thus some retained vertex has no larger value. The reverse inequality follows from attainability of every retained vertex.
\end{proof}
 
\begin{proof}[Proof of Lemma~\ref{lem:quantum-certificate}]
For lengths one and two, the scores and corrections are unchanged, so the verification of Lemma~\ref{lem:numeric} applies. For each $r=3,4,5$,
the checker \texttt{verify\_\allowbreak quantum\_\allowbreak surrogate.py} computes the rational numbers $\zeta_r(s,i)$ and performs the propagation of
Lemma~\ref{lem:quantum-hull}. All coordinates are scaled by common positive denominators to integers, so hull orientation tests and slack comparisons are exact. \vspace{3mm}
 
\noindent The minima are recorded in Table~\ref{tab:quantum-slack}. Each is at least $\sigma$, and the minimum for clauses of length two with $o=1$ is exactly $\sigma$ from~\eqref{eq:sigma}. This proves the inequality for every ordered tuple, including tuples with repeated endpoint types.
\end{proof}

\begin{table}[ht]
\centering
\caption{Minimum pairwise-certificate slack at $\rho=0.7428$,
separated by comparison truth value. The displayed decimals
are rounded; the verification uses exact rational values.}
\label{tab:quantum-slack}
\begin{tabular}{@{}crr@{}}
\toprule
Clause length & $o=0$ & $o=1$\\
\midrule
1 & $0.0932914438724$ & $5.27993258464\times10^{-6}$\\
2 & $0.446031434858$ & $3.63532996427\times10^{-6}$\\
3 & $0.569204330728$ & $0.00844707538655$\\
4 & $0.655742155283$ & $0.0132483325777$\\
5 & $0.727792224428$ & $0.0477289897278$\\
\bottomrule
\end{tabular}
\end{table}
 
\noindent\textbf{Independent check.}
A second exact checker, \texttt{exact\_\allowbreak conjugate\_\allowbreak check.py}, uses
\begin{align*}
    -\frac{U^2}{2N_r}=\min_{\mu\ge0}\left\{\frac{N_r\mu^2}{2}-\mu U\right\}.
\end{align*}
The restriction $\mu\ge0$ is valid because $U\ge0$. For a fixed $\mu$, the endpoint minimizations separate. For truth value zero all endpoints must be false; for truth value one, symmetry permits fixing one endpoint to be true and allowing the others to be arbitrary. Rational lower envelopes partition
the $\mu$-axis into finitely many intervals. Minimizing the resulting quadratic on each interval reproduces all six length-three to length-five minima exactly. \vspace{3mm}

\noindent\textbf{Data for Remark~\ref{rem:quantum-range}.}
The checker \texttt{verify\_\allowbreak strengthened\_\allowbreak ratio.py} recomputes all ten minima at the target $0.7428036<\rho+\sigma$, checks that each decreases by exactly $(0.7428036-\rho)o$, records $\rho+\sigma$, and evaluates the eight-clause instance of that remark. 

\bibliographystyle{plain}
\bibliography{ref}

\end{document}